\documentclass[acmsmall,screen]{acmart}

\AtBeginDocument{%
  }

\setcopyright{acmlicensed}
\copyrightyear{2026}
\acmYear{2026}
\acmDOI{XXXXXXX.XXXXXXX}
\acmConference[Conference acronym 'XX]{Make sure to enter the correct
 conference title from your rights confirmation email}{June 03--05,
  2026}{Woodstock, NY}
\acmISBN{978-1-4503-XXXX-X/2018/06}

\usepackage{enumitem}
\usepackage{lipsum}
\usepackage{array}
\usepackage{wrapfig}
\usepackage{subcaption}
\usepackage{pgfplots}
\usepgfplotslibrary{groupplots}
\pgfplotsset{compat=1.17}
\usepackage{amsmath,amsfonts}
\usepackage[noend]{algpseudocode}
\usepackage{graphicx}
\usepackage{textcomp}
\usepackage{float}
\usepackage{listings}
\usepackage{xspace}
\usepackage{multirow}
\usepackage{amsthm}

\usepackage{balance}
\usepackage{algorithm}
\usepackage{algpseudocode}
\usepackage{colortbl}
\usepackage{subcaption}

\usepackage[skins]{tcolorbox}
\usepackage{xcolor}
\usepackage{multicol}
\usepackage{soul}
\usepackage{framed}
\usepackage{booktabs}

\usepackage{MnSymbol}

\usepackage{booktabs}
\usepackage{multirow}
\usepackage{siunitx}
\newcommand*\colourcheck[1]{%
	\expandafter\newcommand\csname #1check\endcsname{\textcolor{#1}{\ding{52}}}%
}
\colourcheck{blue}
\colourcheck{green}
\colourcheck{red}

\definecolor{custom-blue}{rgb}{0,0,0}
\definecolor{blue}{rgb}{0,0,0}

\newtcolorbox{boxB}[2][]{%
  enhanced,colback=white,colframe=black,coltitle=black,
  sharp corners,
  toprule=1.0pt,
  rightrule=0.3pt,
  leftrule=0pt,
  bottomrule=0pt,
  fonttitle=\itshape\scshape\large,
  left=0pt,right=5pt,top=5pt,bottom=3pt,
  attach boxed title to top right={yshift=-0.3\baselineskip-0.4pt,xshift=-5mm},
  boxed title style={tile,size=minimal,left=0.2mm,right=0.5mm,
    colback=white,before upper=\strut},
  title=#2,#1
}

\newtcolorbox{promptbox}[1][]{ 
  colback=lightgray!10,  
  colframe=gray,      
  fonttitle=\bfseries,    
  fontupper=\tiny,
  title={\tiny #1},
  before=\definecolor{royalblue}{rgb}{0.2549, 0.4118, 0.8824} 
}

\newcommand{\tool}{\textsc{Raven}\xspace}

\newboolean{showcomments}
\setboolean{showcomments}{true}
\ifthenelse{\boolean{showcomments}}
 { \newcommand{\mynote}[2]{
      \fbox{\bfseries\sffamily\scriptsize#1}
        {\small$\blacktriangleright$\textsf{\emph{#2}}$\blacktriangleleft$}}}
        { \newcommand{\mynote}[2]{}}

\usepackage{tikz}

\newtheorem{Key Idea}{Key Idea}

\newcolumntype{L}[1]{>{\raggedright\arraybackslash}p{#1}}

\newcommand{\code}[1]{{\footnotesize\texttt{#1}}}
\usepackage{amsthm}
\definecolor{dkgreen}{rgb}{0,0.6,0}
\definecolor{gray}{rgb}{0.5,0.5,0.5}
\definecolor{lightgray}{rgb}{211, 211, 211}
\definecolor{mauve}{rgb}{0.58,0,0.82}

\definecolor{dkgreen}{rgb}{0,0.6,0}
\definecolor{custom-red}{rgb}{1,0,0}
\definecolor{my-blue}{rgb}{0,0,1}
\definecolor{gray}{rgb}{0.5,0.5,0.5}
\definecolor{mauve}{rgb}{0.58,0,0.82}

\definecolor{c1}{HTML}{f4cccc}
\definecolor{c2}{HTML}{f5cdcd}
\definecolor{c3}{HTML}{fffcfc}
\definecolor{c4}{HTML}{ffffff}
\definecolor{c5}{HTML}{ffffff}
\definecolor{c6}{HTML}{fffdfd}
\definecolor{c7}{HTML}{f5cfcf}
\definecolor{c8}{HTML}{fffbfb}
\definecolor{c9}{HTML}{ffffff}
\definecolor{c10}{HTML}{fffdfd}
\definecolor{c11}{HTML}{fefafa}
\definecolor{c12}{HTML}{fef7f7}
\definecolor{c13}{HTML}{ffffff}
\definecolor{c14}{HTML}{fffefe}
\definecolor{c15}{HTML}{ffffff}
\definecolor{c16}{HTML}{fefafa}
\definecolor{c17}{HTML}{fdf3f3}
\definecolor{c18}{HTML}{fffefe}
\definecolor{c19}{HTML}{fdf5f5}
\definecolor{c20}{HTML}{ffffff}

\begin{document}







\title{Bridging the Visual-to-Code Gap in Android Fault Localization via Polyglot Code Graphs}



\setcopyright{none}

\renewcommand\footnotetextcopyrightpermission[1]{} 

\settopmatter{printacmref=false, printfolios=false}



\author{Hridya Dhulipala}
\email{hridya.dhulipala@utdallas.edu}
\affiliation{%
  \institution{The University of Texas at Dallas}
  \city{Richardson}
  \state{Texas}
  \country{USA}
}

\author{Tien N. Nguyen}
\email{tien.n.nguyen@utdallas.edu}
\affiliation{%
  \institution{The University of Texas at Dallas}
  \city{Richardson}
  \state{Texas}
  \country{USA}
}

\begin{abstract}
Functional UI bugs in Android apps are difficult to localize because they
manifest as incorrect GUI behavior rather than crashes or exceptions, and their
root causes often span UI interactions, XML layouts, Kotlin/Java code, resource
bindings, and framework callbacks. We present \tool, a framework for localizing such bugs from issue reports. 
It uses a
vision-language model to reconstruct UI interaction sequences from reproduction
steps, screenshots, or videos, and adaptively replays them on an Android emulator
to ground GUI-level symptoms in runtime evidence. It then builds an
execution-guided Polyglot Heterogeneous Dependency Graph (HDG) by combining
parser-derived candidate dependencies, emulator execution, and validated
LLM-assisted cross-artifact links among UI actions, widgets, XML layouts,
resources, Kotlin/Java code, generated bindings, and lifecycle callbacks.
Finally, {\tool} {\color{blue}performs iterative graph-guided root-cause analysis, progressively traversing execution-grounded HDG dependencies and inspecting connected source artifacts while retaining localization history until it identifies the code that best explains the observed failure.}

\end{abstract}

\maketitle

\section{Introduction}
\label{sec:intro}

{\color{blue}Functional bugs in mobile applications remain difficult to debug even after they have been detected. Unlike crashes, which often expose stack traces, exception messages, or failing assertions that directly anchor the failure to source code, functional UI bugs typically manifest only as incorrect application behavior: a button becomes disabled unexpectedly, a view displays stale information or a user action produces an inconsistent state. In such cases, the observed symptom provides little to no direct evidence about the code responsible for the bug. The faulty behavior may have originated due to an incorrect callback, state-management routine, resource binding, lifecycle handler, or helper method that is neither named in the report nor lexically similar to the visible symptom. Thus, localizing a functional UI bug requires reasoning across the boundary between UI events and source code, and then across multiple languages and artifact types. It also requires preserving the causal and temporal relationships among these artifacts, since the code that ultimately produces the incorrect UI state may be several dependency steps removed from the visible symptom.}

We refer to this mismatch as the {\bf \em visual-to-code gap}: the failure is observed as a
GUI-state discrepancy, but the cause is encoded in source-level entities that may
not share names, syntax, or direct textual similarity with the observed symptom.

{\color{blue}Debugging such failures typically requires developers to manually bridge this gap between what is visible at the interface and what occurred in the implementation. A developer may need to inspect the issue report, screenshots, or screen recordings, reproduce or replay the interaction, determine which UI elements and state transitions are involved, search the repository for corresponding layouts, resources, callbacks, or model logic, and iteratively trace control and data dependencies until a plausible source-level cause is identified. This process can require substantial manual effort because the relevant evidence is fragmented across the UI, runtime behavior, and heterogeneous source artifacts. }


Android applications further complicate this problem because they are inherently
{\bf \em polyglot} and event-driven. This creates a {\bf \em cross-language reasoning gap}. A single UI behavior may involve XML layout declarations,
Kotlin callbacks, Java helper classes, generated resource identifiers, Android framework
callbacks, and runtime UI states. 
For instance, in a Simplenote Android bug (refer to Fig.~\ref{fig:issue_report}), a SAVE button is first correctly enabled
by a Kotlin text-change handler, but a later configuration-change callback triggered
by device rotation overwrites the state and disables the button. 
Identifying the root cause requires bridging the visual symptom and the underlying XML, Kotlin, and Android lifecycle logic.
The control flow is also implicit: user
actions trigger callbacks, callbacks update view models or UI properties, lifecycle events
may occur between actions, and later callbacks may overwrite earlier UI states. Thus,
localizing a functional UI bug requires reasoning across the boundary between UI
events and source code, and then across multiple languages and artifact types.


{\color{blue}Modern general-purpose coding agents such as Codex, Cursor, and Gemini have reduced some of this burden by combining repository exploration, code modification, and validation within a single repair workflow. However, the root-cause localization they perform is typically implicit in this process rather than treated as a separately grounded diagnostic step. This limitation is particularly important for Android functional UI bugs, where the causal path may span UI states, framework callbacks, XML/resources, generated bindings, and Kotlin/Java logic that are only weakly reflected in the issue report. Thus, the final repair provides limited visibility into whether the agent actually identified the root cause or merely found a modification that suppresses the observed symptom.}


In brief, the {\bf \em Root Cause Analysis of Android functional UI bugs} is not simply repository search. It requires reconstructing a UI-level execution, grounding that execution in runtime UI evidence, and reasoning over a polyglot dependency structure that connects UI actions, XML widgets, Kotlin/Java code, resources, generated bindings, and Android callbacks.

In this paper, we propose \tool, an execution-grounded multi-agent framework for localizing
functional Android UI bugs. {\tool} decomposes localization into three coordinated tasks: 
{\color{blue}reconstructing runtime evidence from the reported functional bug, then building a failure-specific Polyglot Heterogeneous Dependency Graph (HDG) of the repository that acts as the bridge between the UI behavior to Android source artifacts, and performing iterative graph-guided root-cause analysis, in which the localization agent progressively inspects graph-connected artifacts and accumulates traversal history until it identifies the source-level cause.}
%

{\color{blue}Given an issue report and its available textual and/or visual context (which includes steps to reproduce the bug), {\tool} reconstructs the reported interaction in an Android emulator to expose the runtime behavior associated with the failure. During execution, it records the UI actions, state transitions, widgets, resource identifiers, callbacks, and covered source entities involved in the failure path. These observations provide the execution context used to connect the visible UI bug to its source-level root cause.}

Next, {\tool} constructs an 
Polyglot Heterogeneous Dependency Graph (HDG) that connects UI actions, widgets, XML layouts, resources, generated bindings,
Kotlin/Java code, and Android framework callbacks involved in the reproduced bug.
The HDG combines parser-derived dependencies, emulator evidence, and LLM-assisted
cross-artifact links, while validating inferred edges against resource resolution,
callback logs, and runtime observations. This graph captures the event, binding,
control-flow, data-flow, temporal, and overwrite relations needed to explain how a
UI symptom propagates to source-level entities. Finally, \tool uses an LLM as a localization component to reason over the graph and rank faulty methods/files. Rather than asking the LLM to inspect the entire project directly, \tool provides it with an execution-grounded representation of the reproduced failure and its expanded cross-language dependency paths. 

This paper makes the following contributions:

\begin{itemize}[leftmargin=*]

  \item We present \tool, a multi-agent that uses a VLM to reconstruct UI
  interaction sequences from issue reports and grounds them through adaptive emulator
  replay.

  \item We propose a dynamic heterogeneous dependency graph that connects UI actions,
  and code elements across languages.

  \item We evaluate \tool to show its 
  effectiveness in localizing functional UI bugs. {\bf \em Data and code are available at~\cite{ravengithub}}.
\end{itemize}

\section{Motivation}
\label{sec:motivation}

\begin{figure}[t]
  \centering
  \includegraphics[width=3in]{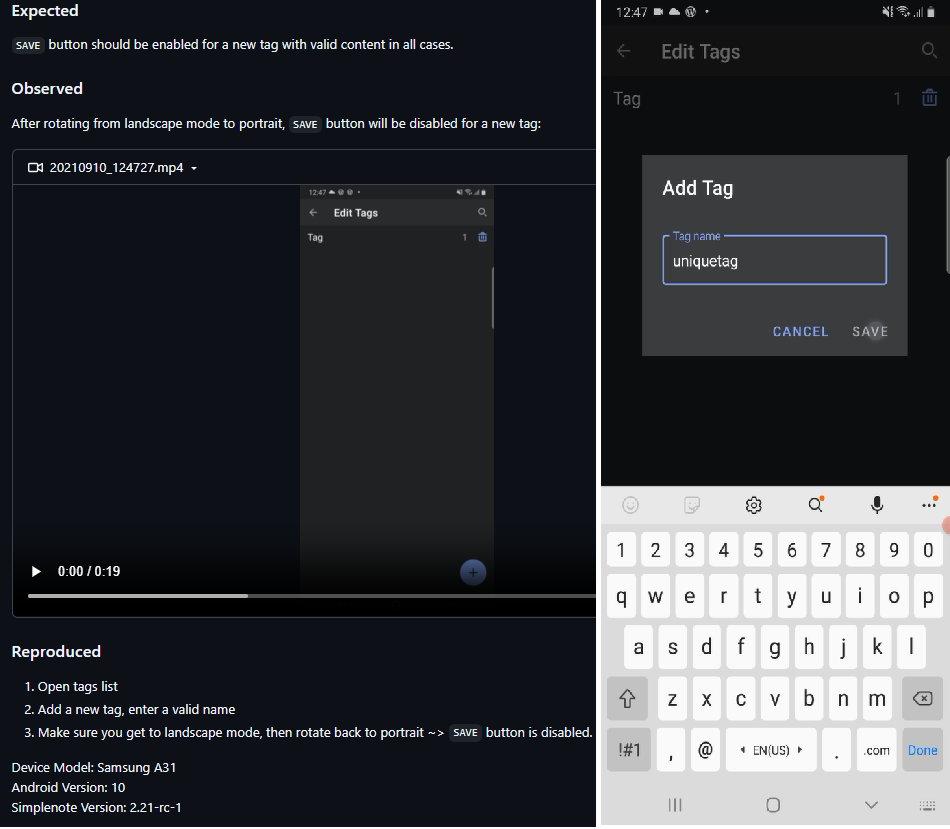} 
  \vspace{-1pt}
  \caption{Simplenote GitHub issue \#1483. The report specifies expected and observed behavior and 
           includes a screen recording with a three-step reproduction sequence. "SAVE" button was disabled after screen rotation.}
  \label{fig:issue_report}
\end{figure}

{\color{custom-blue}We illustrate the fault localization problem using a real functional UI bug in Simplenote Android app (GitHub issue report \#1483 \cite{Motivation}, Fig.~\ref{fig:issue_report}).}
The bug manifests as incorrect UI behavior rather than a crash or exception: 
``{\em the SAVE button should be enabled for a new tag with valid content in all cases.}'' 
In addition to hardware-device and software-version metadata, the report describes the 
observed and expected behaviors, provides steps to reproduce the bug, and includes a 
video clip recording them. The goal is to identify the method/file responsible for this
incorrect UI state, even though the report describes only UI-level behavior.
Identifying the root cause of this functional UI bug is challenging as follows:

{\bf \em Challenge 1. [{\bf \em UI interaction sequence}]}. 
Reproducing the bug requires a UI sequence involving 
device events. 
{\color{custom-blue}The user types a valid tag name, observes that the \code{SAVE} button correctly become enabled, rotates the device to landscape and back to portrait, and finds the \code{SAVE} button now disabled despite the tag field still holding valid input.}
{\color{custom-blue}Automation is challenging since semantic reproduction steps (e.g., ``add a new tag'' or ``rotate back'') must be translated into concrete interactions with the UI hierarchy, including widget selection, text entry, and device-level~commands.}



{\color{custom-blue}{\bf \em Challenge 2. [{\bf \em Linking UI-level events/widgets to polyglot artifacts}]}. 
After reproducing the bug, the developer must determine which program artifacts are responsible for the observed UI behavior. This is challenging because the behavior spans multiple layers of the Android software stack, connected through different types of artifacts (e.g., R.id symbols, view-binding fields, and resource aliases):}


\begin{enumerate}[leftmargin=*,label=\textbf{(\arabic*)}]
  \item The {\bf XML} layout, which defines the \code{SAVE} button and 
        its initially disabled state.
  \item The {\bf Kotlin} \code{TextWatcher} in 
        \code{TagDialogFragment.kt}, which computes the button's enabled
        state based on the content of the tag field.
  \item The {\bf Android framework/lifecycle layer}, where the device rotation is
translated into change callbacks that are not explicitly invoked by
application code.
\end{enumerate}

{\bf \em Challenge 3. [{\bf \em Fault localization via cross-language dependency and event-order reasoning}]}. 
Because the UI symptom and the faulty callback share little textual similarity,
surface-level matching is unlikely to identify the root cause.
A developer must trace cross-language dependencies and orders.
The key reasoning step is temporal as well as data-dependent that
eventually leads to \code{TagDialogFragment.kt}:~the 
\code{TextWatcher} first computes the correct enabled state for the
\code{SAVE} button, but a later \code{onConfigChanged()} callback invokes
\code{viewModel.close()} and overwrites that state. Existing tools can recover
parts of that, 
but do not provide execution-grounded hints that connect the cross-language elements.




\section{{\tool} Overview}

\begin{figure}[t]
  \centering
  \includegraphics[width=3.1in]{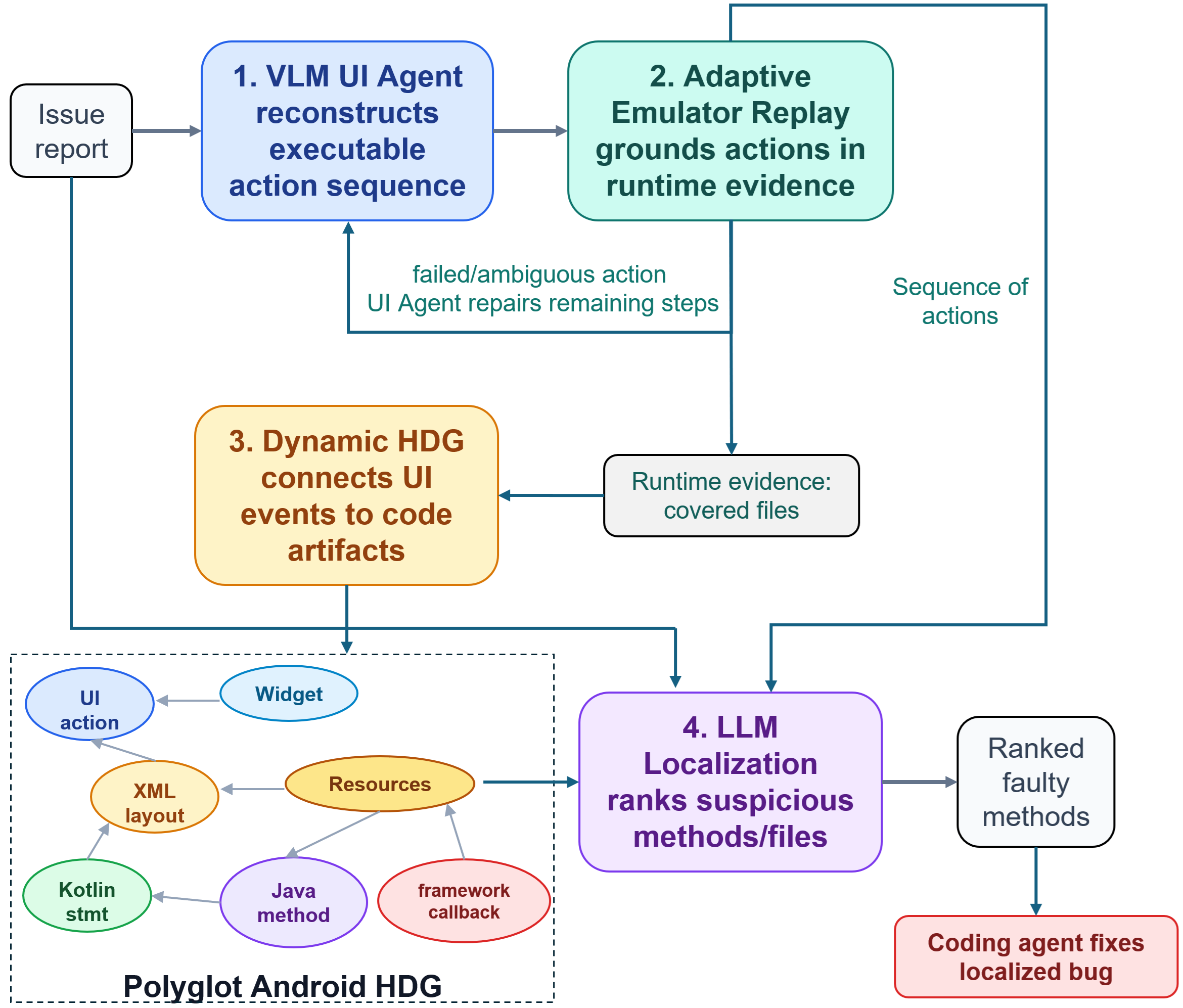}
  \vspace{-3pt}
  \caption{{\tool} Fault Localization Agentic Framework}
  \label{fig:workflow}
\end{figure}

{\tool} {\color{custom-blue}(stands for Root-cause Analysis via Verified causal rEasoNing)} is a multi-agent framework with specialized VLM/ LLM agents
to localize functional UI bugs in an Android app from issue reports. 
Starting from the issue report, {\tool} first reconstructs the interaction that exposes the bug, then replays that interaction on an emulator to collect runtime evidence, uses that evidence to construct a failure-specific Polyglot Heterogeneous Dependency Graph (HDG), and finally traverses the HDG with an LLM to identify the source-level root cause.

{\bf \em Step 1. [{\bf \em VLM-guided UI interaction reconstruction}]}. {\tool} first converts the issue report into an executable representation of the failing interaction. Because functional UI bugs often provide no crash trace or exception, the relevant evidence may be distributed across reproduction steps, screenshots, screen recordings, and textual descriptions of expected and observed behavior. A VLM-based UI agent jointly interprets these artifacts to generate an ordered sequence of UI actions together with expected GUI-state assertions. The output of this stage is an initial UI action script describing how to reach and expose the reported failure.

{\bf \em Step 2. [{\bf \em Runtime grounding and adaptive replay of UI actions}]}. {\tool} next executes the reconstructed action sequence on an Android emulator. Semantic action targets are first matched against the current UI hierarchy and resolved to screen coordinates for execution. When no reliable hierarchy match exists, {\tool} falls back to coordinates inferred from the visual context. During replay, {\tool} records the active screens, interacted widgets, UI hierarchy snapshots, resource identifiers, callback invocations, covered methods/files, and GUI-state changes before and after each action. If an action fails, targets an incorrect widget, or reaches an unexpected state, the current screenshot, UI hierarchy, failed action, and recent execution history are returned to the UI agent, which revises the remaining actions. Replay continues until {\tool} reaches a GUI state consistent with the reported failure. The result is an execution trace that grounds the visible symptom in concrete runtime artifacts.



{\bf \em Step 3. [{\bf \em Execution-guided polyglot HDG construction}]}.
{\tool} then uses the replay evidence to construct a failure-specific Polyglot Heterogeneous Dependency Graph (HDG). The graph connects the observed UI failure to the Android artifacts involved in producing it, including UI actions, runtime widgets, XML layouts, resources, generated bindings, Kotlin/Java statements and methods, and framework callbacks. Its edges are are of 3 types. {\em Deterministic edges} are recovered directly from parsers, source analysis, or Android resource resolution. {\em Runtime-supported edges} are established from replay evidence such as callback traces, UI hierarchies, coverage, and observed state transitions and {\em LLM-inferred}, evidence-checked edges are proposed only when cross-artifact relations cannot be reliably recovered through the first two mechanisms. An LLM-inferred edge is retained only if it conforms to the fixed HDG taxonomy and satisfies edge-specific evidence checks, such as a matching resource/binding identifier, an observed callback relation, or a source statement capable of modifying the relevant UI property. The resulting graph therefore forms an execution-grounded search space that connects the observed UI symptom to the source artifacts.

{\bf \em Step 4. [{\bf \em Iterative Graph-guided LLM root-cause localization}]}.
Finally, {\tool} performs root-cause analysis by traversing the execution-relevant HDG rather than inspecting the repository as a whole (Fig.~\ref{fig:hdg_reasoning}). The localization agent begins from the failed UI-state node and receives the failure context, including the issue report, expected and observed behavior, runtime trace, and neighboring HDG relations. It selects the most suspicious connected artifact, retrieves the corresponding source snippet, and reasons about whether that artifact explains the failure. If not, the agent follows the most plausible outgoing HDG dependency to the next artifact. The selected artifact, source snippet, supporting evidence, traversed relation, and reasoning are accumulated as localization history and supplied to the next iteration, allowing later decisions to incorporate the complete causal path explored so far. Lastly, {\tool} returns the source entities on the selected traversal path in reverse traversal order, placing the entity identified as the root cause first, followed by the preceding methods/files that led to it.

The prompts for all agents are provided in our data.

\section{VLM-Guided UI Action Reconstruction and Runtime Grounding}
\label{sec:vlm-ui-agent}

{\tool} treats bug reproduction as an adaptive translation problem: {\color{custom-blue}it converts a multimodal bug report into a UI action script, executes it on an Android emulator, and uses the emulator feedback to adaptively revise the script when execution deviates from the intended path.}


\paragraph{Input}
Let an issue report be represented as
\[
  R = \langle T, B_{\mathrm{exp}}, B_{\mathrm{obs}}, P, o_0, M_v\rangle
\]
where $T$ is the textual description, $B_{\mathrm{exp}}$ and
$B_{\mathrm{obs}}$ are the expected and observed behaviors, $P$ is the set of
natural-language reproduction steps, $o_0$ is the initial state, and $M_v$ is the optional multimodal evidence, e.g., screenshots or a clip.

We denote the operation vocabulary as $\mathcal{A}$, which includes
the operations such as \code{Tap}, \code{Type}, \code{Swipe}, \code{Back}, \code{Rotate}, \code{Assert}, etc.
Each action $a_i \in \mathcal{A}$ is parameterized by its target and arguments.
For example, \textsc{Tap} may target a widget by resource id, visible text, or
screen coordinates; \textsc{Type} contains an input string. \textsc{Assert} records an expected UI
property that should hold after executing the preceding actions.

\paragraph{Output}
The output of the VLM UI Agent is a high-level executable action script
\(S=\langle a_1,\ldots,a_n\rangle\). Each action \(a_i\) is later {\color{custom-blue}executed via}
a concrete emulator command \(c_i\), producing the command sequence
\(C=\langle c_1,\ldots,c_n\rangle\).

\paragraph{Action reconstruction}
The VLM UI Agent performs action reconstruction by jointly interpreting textual
and visual evidence. Formally, it estimates an action sequence as
\[
  \hat{S}
  =
  \arg\max_{S}
  \Pr(S \mid T, B_{\mathrm{exp}}, B_{\mathrm{obs}}, P, M_v, o_0),
\]
{\tool} implements
this inference through a structured VLM prompt that asks the agent to produce
a list of executable actions. Each action must specify: (1) the operation type,
(2) the target widget or device event, (3) the concrete argument values, and
(4) the expected UI state after the action. The agent is instructed to prioritise
stable widget locators, like visible text and resource identifiers from the
UI, over raw coordinates.

For issue reports with videos, each video clip is converted into a
sequence of frames $M_v = \langle m_1, m_2, \ldots, m_k \rangle,$
from which the VLM identifies visible screens, interacted widgets, text input,
and device-level events. 

\paragraph{Running example}
In Fig.~\ref{fig:issue_report}, 
the observed behavior is that,
after rotating the device from landscape mode back to portrait mode, the
\code{SAVE} button becomes disabled. From $R$, the UI Agent
reconstructs the following executable script:

\begin{lstlisting}[language=Python,basicstyle=\ttfamily\scriptsize]
tap(text="Tags")                    # open tags list
tap(text="Add Tag")                 # create a new tag
type_text("uniqueTag")              # enter a valid tag name
assert_enabled(text="SAVE")         # SAVE should be enabled

rotate(orientation="landscape")           # device event
wait_until_screen_stable()

rotate(orientation="portrait")     # device event
wait_until_screen_stable()

assert_enabled(text="SAVE")    # expected, but fail
\end{lstlisting}


{\color{custom-blue} The exact widget locations may vary across application versions and UI states. RAVEN executes tap and swipe actions as coordinate-based Android Debug Bridge (ADB~\cite{android_adb}) commands using screen positions predicted by the VLM rather than live widget selectors. Replay is considered successful when the resulting GUI state matches the reported bug behavior, even though that state represents an application failure.}



\paragraph{Handling text-based reports}
Not all issue reports include videos or screenshots. 
Thus, {\tool} generates an initial script from textual reproduction steps and relies on the emulator execution feedback to resolve targets. 

\paragraph{Executable-script generation}
After the UI agent produces a high-level action sequence, {\tool} converts it into an
emulator script. A translation function $\Gamma(a_i, H_t) \rightarrow c_i$
maps each high-level action $a_i$ and current UI hierarchy $H_t$ to a
concrete emulator command $c_i$. For example, a \textsc{Tap} action is translated
to a semantic widget selection when the target can be found in $H_t$; otherwise,
it is translated to a coordinate-based tap. A \textsc{Type} action is translated to a
text-input command, and a \textsc{Rotate} action is converted to an emulator
orientation command. The resulting command sequence $C = \langle c_1, c_2, \ldots, c_n \rangle$
is executable on the Android emulator and is used in the next stage for
runtime grounding.

\paragraph{Adaptive replay}
During replay, {\tool} executes \(C\) step by step. After each action \(c_i\),
it records the new observation \(o_i\)=\(\langle I_i,H_i\rangle\), where \(I_i\)
is the screenshot, \(H_i\) is the UI hierarchy. 
We trigger repair when: 1) the target widget is not found in the current UI
hierarchy, 2) multiple candidate widgets match the locator, 3) the action causes
a screen different from the predicted one, or 4) the post-action assertion cannot be evaluated.
In those cases, {\tool} returns \(\langle o_i,c_i,a_i,S_{<i}\rangle\) to the VLM to repair the remaining actions.

\paragraph{Termination}
Replay stops when the observed behavior matches \(B_{\mathrm{obs}}\), the
script completes, or a retry budget is exhausted.
Let \(q\) be the UI predicate extracted from \(B_{exp}\), and 
\(\mathrm{eval}(q,o_i)\) be its value on observation \(o_i\). Replay is considered
successful when the action script reaches the expected interaction context but
\(\mathrm{eval}(q,o_i)\) disagrees with \(B_{exp}\) in the same way described by
\(B_{obs}\). For example, $\mathrm{eval} (q,o_i)$=false.
The replay produces
$ \mathcal{E}_{\tau}=\langle \tau,L,H,F_{\tau}\rangle,$
where \(\tau\) is the reproduced execution trace, \(L\) is the emulator log,
\(H=\langle H_0,\ldots,H_n\rangle\) is the sequence of UI snapshots,
and \(F_{\tau}\) is the covered files.

\paragraph{Collecting covered files during replay}
{\color{custom-blue}During emulator replay, {\tool} collects a runtime execution trace provided by the emulator consisting of the methods and Android callbacks executed during the replayed UI sequence.}
Let $Exec_{\tau}$=$\{ m \mid m \text{ is executed during } \tau \}$
be the set of executed Kotlin/Java methods and callbacks. {\tool} maps each
method \(m \in Exec_{\tau}\) to its declaring source file through compiler
debug metadata, bytecode-to-source mappings, or parser-derived method
locations. The covered-file set is then defined as

$
  F_{\tau} =
  \{ file(m) \mid m \in Exec_{\tau} \}
  \cup
  F_{\mathrm{res}}
  \cup
  F_{\mathrm{xml}},
$


{\color{custom-blue} where \(F_{\mathrm{xml}}\) contains XML layout files defining widgets observed in the runtime UI hierarchy, and \(F_{\mathrm{res}}\)  contains the associated Android resource files referenced by those layouts, bindings, or executed entities. Rather than reasoning over the entire project, {\tool} restricts subsequent analysis to this dynamically covered set. The set of files will be expanded further through program dependencies (Section~\ref{sec:hdg}).}


\section{Polyglot Heterogeneous Dependency Graph}
\label{sec:hdg}

After the emulator replay validates the UI action sequence, {\tool} constructs
a Polyglot Heterogeneous Dependency Graph (HDG) for Android to connect the observed UI
failure to the code that participates in the failure. 
Its key design principle is to combine static completeness with dynamic relevance. It
first invokes external parsing and analysis tools (Joern~\cite{joern-2014}, tree-sitter~\cite{treesitter}) to build a conservative
candidate graph from the covered and expanded files. It uses emulator execution logs,
UI hierarchy snapshots, callback traces, and runtime coverage to retain only
the nodes and edges involved in the reproduced run. This
execution-guided filtering removes irrelevant static dependencies and produces
a focused graph for bug localization.

\paragraph{Graph Definition}
Given a reproduced trace \(\tau\), emulator logs \(L\), UI hierarchy snapshots \(H\), and the set of covered files \(F_\tau\), {\tool} constructs a bug-specific HDG
\[
G_\tau=(V,E,\phi,\psi,\omega,\rho),
\]
where \(V\) is the set of nodes, \(E\subseteq V\times V\) is the set of directed dependency edges, \(\phi:V\rightarrow\mathcal{T}_V\) maps each node to a node type, \(\psi:E\rightarrow\mathcal{T}_E\) maps each edge to an edge type, \(\omega\) records the evidence supporting each node or edge, and \(\rho:E\rightarrow\{\textsc{Deterministic},\textsc{Runtime},\textsc{LLM-Evidence}\}\) records the provenance of each dependency. Evidence may originate from source-code parsing, Android resource resolution, UI hierarchy snapshots, emulator logs, callback traces, dynamic coverage, or source-level checks performed for an LLM-inferred relation.

The node set $V$ contains artifacts from the UI layer, resource layer,
application-code layer, and framework layer:
$\mathcal{T}_V =
\{
\textsc{UIAction}, \textsc{Widget}, \textsc{UIState},
\textsc{XMLNode},
$\textsc{Resource},
\textsc{KotlinStmt},\\ \textsc{KotlinMethod},
\textsc{JavaStmt}, 
$
$\textsc{JavaMethod},
\textsc{FrameworkCallback}, etc.
\}.

Each node is defined in the UI hierarchy and in each language.
A \textsc{UIAction} node represents an executed user or device action, such as
\textsc{Tap}, \textsc{Type}, or \textsc{Rotate}. A \textsc{Widget} node
represents a runtime UI element observed in the emulator UI hierarchy. A
\textsc{UIState} node represents an observed widget property, such as
\code{enabled}, \code{text}, \code{visibility}, or \code{checked}.
\textsc{XMLNode} and \textsc{Resource} nodes represent layout elements and
Android resources. 
A \textsc{FrameworkCallback} node represents
Android framework callbacks, such as lifecycle, listener, or
configuration-change callbacks. A \textsc{GenSymbol} node represents Android-generated identifiers or binding
fields, such as \code{R.id.save} or a view-binding field, that connect XML elements
to source-code references.

The set $E$ contains intra-language and cross-language edges:
\[
  \mathcal{T}_E =
  \mathcal{T}_E^{intra}
  \cup
  \mathcal{T}_E^{cross}.
\]
$\mathcal{T}_E^{intra} =
\{
\textsc{Calls}, \textsc{Controls}, \textsc{Defines}, \textsc{Uses}\}
$.

Cross-artifact edges connect entities across UI, XML, resource, Kotlin, Java,
generated binding, and framework layers:

$
\mathcal{T}_E^{cross}$ =
$
\{
\textsc{ResolvesTo}, \textsc{DeclaredIn}, \textsc{Overwrites}, \textsc{ActsOn},
\textsc{BindsTo}$,
\textsc{Triggers}, \textsc{Updates}
\}.

{\color{custom-blue} \textsc{ResolvesTo} connects XML attributes or layout nodes to resources. \textsc{DeclaredIn} connects a runtime widget to~its XML layout declaration. \textsc{Overwrites} connects a later statement or callback to a UI state previously set by another handler. \textsc{ActsOn} connects a UI action to the runtime widget it manipulates.\textsc{BindsTo} connects XML resources to generated binding fields or references. \textsc{Triggers} connects a UI or device event to the Kotlin/Java callback it invokes and \textsc{Updates} connects a statement to the UI state it modifies.}

{\em Edge provenance.} {\tool} distinguishes three edge statuses. A deterministic edge is derived directly from source analysis or Android resource resolution, such as a parser-recovered Calls relation or a resource identifier that resolves unambiguously to an XML declaration. A runtime-supported edge is established from observations made during the reproduced execution, such as an executed callback triggered after a rotation event or a recorded UI-state update. An LLM-inferred, evidence-checked edge is proposed by the LLM when the relation cannot be recovered reliably by static or runtime mechanisms alone; such an edge is retained only after satisfying the taxonomy and edge-specific evidence requirements described below.

\paragraph{Candidate Graph Construction}
{\tool} first builds a conservative candidate graph using external tools. {\color{custom-blue}For XML files, it parses layout declarations, widget attributes, resource
identifiers, styles, strings, and event-related attributes using Python's parser (ElementTree~\cite{python-elementtreexml})}. For Kotlin and Java files, {\tool} uses Joern~\cite{joern-2014} and lightweight parsers to
extract dependence candidates for intra-language edges, but they do not fully recover Android-specific or cross-artifact dependencies. {\tool} therefore augments them with Android resource resolution, emulator evidence, and LLM-assisted edge recovery.


\paragraph{Coverage-expanded filtering}
A purely dynamic filter may remove relevant code that is not directly observed
in logs or coverage, such as initialization code, generated bindings, resource
definitions, or statements that influence an executed callback indirectly.
Therefore, {\tool} uses coverage-expanded filtering. It first identifies the
observed node set \(V_{\mathrm{obs}}\), including executed methods and
callbacks, interacted widgets, observed UI states, and resource identifiers
seen during replay. It then expands this set over trusted dependency edges:
\[
V_{\tau}^{+}
=
\{ v \in V^{cand}
\mid
\exists u \in V_{\mathrm{obs}},
\mathrm{dist}_{E_{\mathrm{safe}}}(u,v) \le d
\},
\]
where \(d\) is a small expansion bound and \(E_{\mathrm{safe}}\) includes
resource, binding, call, control-flow, and def-use edges.
{\color{custom-blue}The expansion is bounded to a few dependency hops (d=2), allowing {\tool} to retain methods, statements, resources, and generated artifacts that are structurally adjacent to the observed execution while avoiding unrelated portions of the project.}
The final HDG is the
subgraph induced by this expanded set:
$
G_{\tau}=G^{cand}[V_{\tau}^{+}].
$
This rule preserves entities that aren't directly executed but are structurally
connected to the reproduced failure.


\paragraph{LLM-assisted Cross-Artifact Dependency Recovery}
Although external tools recover many syntactic dependencies, some Android
relations are difficult to identify with static~analysis alone. These
include matching a visible widget to its~XML declaration when identifiers are
ambiguous, recognizing that a Kotlin lambda implements a listener, resolving a
generated binding field to an XML element, and inferring that a lifecycle
callback overwrites a UI state set by an earlier handler. To recover these
relations, {\tool} uses an LLM as an assistant.

{\color{custom-blue}The agent takes the current HDG and proposes only evidence-grounded nodes and edges; every proposed entry must include an evidence field. Proposed nodes and edges are accepted if their types conform to the fixed nodes and edges. E.g., BINDSTO requires matching resource ID or generated binding name; UPDATES requires assignment or method call on a UI property; etc. No duplication is allowed.
This prompt-guided, taxonomy-enforced merging allows the LLM to add missing cross-language links while the fixed type system prevents structurally malformed additions.}



The output of this stage is the failure-specific HDG \(G_\tau\).
Such HDG in our example contains the dependencies:
\[
\begin{array}{lcl}
\textsc{Type}(\code{uniqueTag}) & \xrightarrow{\textsc{ActsOn}} &
  \code{tagInput}, \\
\code{tagInput} & \xrightarrow{\textsc{Triggers}} &
  \code{TextWatcher}, \\
\code{TextWatcher} & \xrightarrow{\textsc{Updates}} &
  \code{SAVE.enabled...}, \\
\textsc{Rotate}(\textit{portrait}) & \xrightarrow{\textsc{Triggers}} &
  \code{on...Changed()}, \\
\code{onConfigChanged()} & \xrightarrow{\textsc{Calls}} &
  \code{viewModel.close()}, \\
\code{viewModel.close()} & \xrightarrow{\textsc{Overwrites}} &
  \code{SAVE.enabled}.
\end{array}
\]

\section{LLM-Agent Fault Localization}
\label{sec:llm-localization}


\begin{figure}[t]
  \centering
  \includegraphics[width=5in]{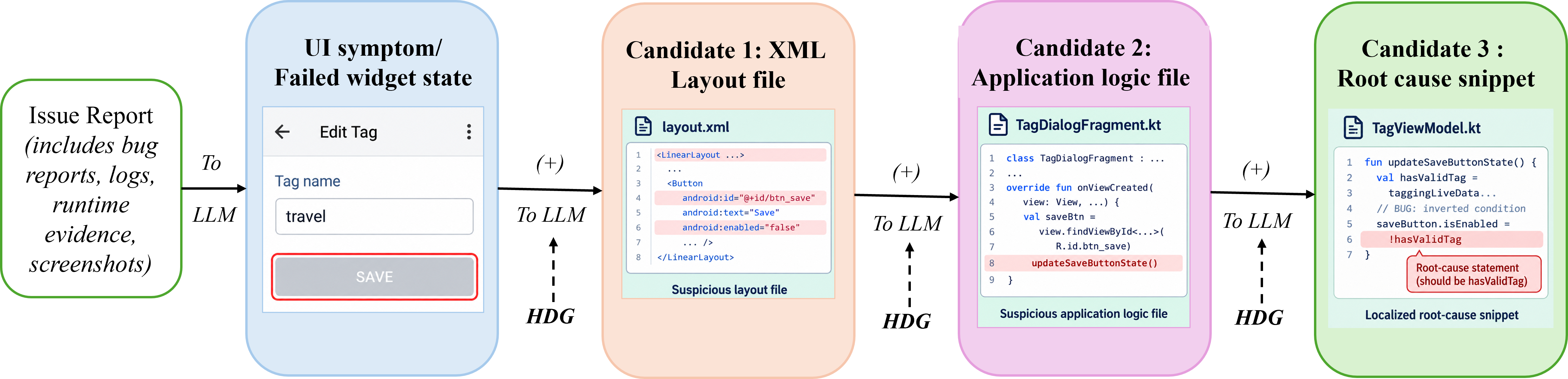}
  \vspace{-3pt}
  \caption{{\tool} Iterative reasoning over the HDG}
  \label{fig:hdg_reasoning}
\end{figure}

{\tool} performs root cause analysis in an iterative manner over the execution-grounded HDG (refer to Fig~\ref{fig:hdg_reasoning}). Rather than asking the LLM to inspect the entire repository or compare all potentially suspicious entities at once, {\tool} begins from the observed UI failure and progressively follows graph-connected artifacts toward the source-level cause. At each iteration, the localization agent inspects one suspicious artifact and its source code, reasons about whether it can explain the failure, and then selects the next graph-connected artifact to investigate. The evidence and reasoning accumulated during earlier iterations are retained as localization history and supplied to subsequent iterations. The input is
\[
  \mathcal{I}_{loc} =
  \langle R, S, \tau, L, H, F_{\tau}, G_{\tau}, q \rangle,
\]
where \(R=\langle T,B_{\exp},B_{obs},P,M\rangle\) is the issue report,
\(S=\langle a_1,\ldots,a_n\rangle\) is the validated UI action sequence,
\(\tau\) is the reproduced execution trace, \(L\) is the emulator log,
\(H\) is the sequence of UI hierarchy snapshots, \(F_{\tau}\) is the set of
covered files, \(G_{\tau}=(V,E,\phi,\psi,\omega)\) is the HDG.
The failed UI property \(q\) is represented as a predicate over a runtime widget
state, e.g., \code{SAVE.enabled=true}. {\tool} extracts \(q\) from the expected and
observed behaviors and grounds it to a \textsc{UIState} node \(v_q\) in the HDG
using the final UI hierarchy snapshot and recorded GUI-state changes. . This node serves as the starting point for root-cause traversal.

{\color{blue}
At localization step \(t\), {\tool} maintains a current graph artifact \(v_t\) together with the accumulated localization history
\[
\mathcal{H}_t
=
\langle
\mathcal{I}_{loc},
(v_1,\Pi_1,r_1),
\ldots,
(v_t,\Pi_t,r_t)
\rangle ,
\]
where \(\Pi_i\) is the evidence associated with the \(i\)-th visited artifact and \(r_i\) is the LLM's reasoning at that step.
The first traversal step starts from \(v_q\). {\tool} identifies graph-connected artifacts that can influence the failed UI state through typed HDG relations such as \code{Updates, Overwrites, Controls, Uses, Calls, Triggers, BindsTo}, and \code{DeclaredIn}. Let
\[
\mathcal{N}(v_t)
=
\{u\in V \mid
u \leftrightarrow v_t
\text{ through an admissible HDG edge}\}
\]
denote the set of graph-connected candidates available from the current node. The LLM receives the failure context, the current artifact, the relevant HDG relations, and the accumulated history, and selects the most suspicious next artifact:
\[
v_{t+1}
=
\operatorname{LLMSelect}
\left(
\mathcal{N}(v_t),
\mathcal{H}_t
\right).
\]
Thus, the HDG determines where the agent is allowed to traverse, while the LLM determines which connected artifact is most causally plausible given the observed failure and the evidence gathered so far. 

Once \(v_{t+1}\) is selected, {\tool} retrieves the corresponding source representation rather than exposing the entire project to the LLM. For each visited artifact, {\tool} constructs an evidence packet
\[
\Pi(v_{t+1})
=
\langle
src(v_{t+1}),
path(v_t,v_{t+1}),
events(v_{t+1}),
states(q),
\omega_{t+1}
\rangle ,
\]
where \(src(v_{t+1})\) is the relevant source snippet, \(path(v_t,v_{t+1})\) records the HDG dependency used to reach the artifact, \(events(v_{t+1})\) contains associated UI actions, callbacks, or log events, \(states(q)\) contains the observed values of the failed property, and \(\omega_{t+1}\) contains the static or runtime evidence supporting the graph relation.
The LLM then evaluates whether the newly inspected artifact can explain the current failure. If it cannot, {\tool} follows the most plausible outgoing dependency to another connected artifact. The newly visited artifact, its code, the traversed HDG edge, and the resulting reasoning are appended to \(\mathcal{H}_t\), producing
\[
\mathcal{H}_{t+1}
=
\mathcal{H}_{t}
\cup
\{(v_{t+1},\Pi(v_{t+1}),r_{t+1})\}.
\]
This accumulated history is included in the next localization prompt. Consequently, later decisions are conditioned not only on the current file or method, but also on the complete traversal path that led to it.


{\em Traversal termination}. At each iteration, the localization agent returns a structured decision, either \code{CONTINUE} or \code{ROOT-CAUSE}. A \code{ROOT-CAUSE} decision is accepted only when the current source entity is connected to the failed UI state through the traversed HDG path and the agent cites at least one supporting source- or runtime-evidence item that explains the expected/observed behavior mismatch.

To prevent hallucinated traversal, Raven only allows the LLM to move to entities represented in \(G_\tau\) and supported by graph or runtime evidence. A visited source entity must either belong to \(F_\tau\) or be reachable from an execution-observed node through the bounded HDG expansion. Each traversal step must also cite the dependency used to reach the next artifact and at least one supporting evidence item from \(\tau\), \(L\), \(H\), or \(\omega\).
This constrains root-cause analysis to an execution-grounded search space while still allowing the LLM to perform semantic reasoning over source code.

{\em Localization output and ordering}. Finally, {\tool} returns the source methods/files visited along the final, most suspicious traversal path. The entity at which \code{ROOT-CAUSE} is declared is ranked first, followed by previously visited source entities in reverse traversal order; file-level rankings are obtained by mapping these entities to their enclosing files and removing duplicates while preserving this order.
}

\section{Empirical Evaluation}
\label{sec:eval}


For evaluation, we seek to answer the following questions:

\textbf{RQ1 [Effectiveness].} How effectively does {\tool} perform fault localization compared to state-of-the-art coding agents?

\textbf{RQ2 [Generalization to Unseen Real-World Data].}
How well does {\tool} generalize to recently reported issues compared to existing AI coding agents?

\textbf{RQ3 [Ablation Study \& Sensitivity Analysis].}
What is the contribution of each agent in {\tool}'s architecture to overall fault localization performance?

\textbf{RQ4 [Impact of Foundation Model Choice].}
How does the choice of underlying model affect {\tool}'s performance?


\subsubsection*{Dataset}
\label{sec:eval_dataset}

This study builds on {\bf RegDroid}, a functional bug dataset introduced by Gu \emph{et al.}~\cite{functional-bugs-study}, which contains 399 real-world bugs from 8 actively maintained Android applications (SimpleNote, AnkiDroid, K-9 Mail, Amaze, Newpipe, AntennaPod, WordPress \& Firefox). We focus on the ``General Programming Error'' category, which includes functional UI faults such as incorrect UI behavior, missing actions, and inconsistent state changes. This category contains 225 bugs and serves as the primary dataset for our experiments. {\color{custom-blue}During setup, we found that the bugs of WordPress and Firefox could no longer be reproduced due to deprecated libraries and therefore, we excluded their bugs from the evaluation.}
This leaves 187 reproducible bugs for our evaluation.


The dataset provides, for each bug, the buggy APK of the app, the links to the corresponding Github issue report and to the patch,  enabling end-to-end analysis from user-visible failure to code-level fix. These bugs span multiple languages and artifact types (e.g., Java/Kotlin, XML files, build
scripts). Some issues contain video clips for bug reproduction.

\subsection{Effectiveness in Fault Localization (RQ1)}
\label{sec:rq1}


\subsubsection{Experimental Procedure}

We compare {\tool} with three state-of-the-art AI coding agents: {\bf Claude Code(+ Opus 4.7)~\cite{anthropic2025claudecode}}, {\bf Cursor (+ Gemini Pro 3.1)~\cite{cursor2025}}, and {\bf Codex (+ GPT-5.6 Luna)~\cite{openai2025codex}}. 
This enables us to compare {\tool} (+GPT-5.6 Luna) against the coding agents with their state-of-art foundation models. {\tool} uses its emulator-grounding and HDG construction pipeline, while baselines use their native repository-navigation and reasoning workflows. Our comparison evaluates complete localization workflows rather than controlling the evidence supplied to their base models.


{\color{custom-blue}For each repo-level issue in RegDroid, we clone the corresponding Android application repository and collect the issue report together with all available artifacts, including screenshots, screen recordings, and externally linked videos. For Youtube videos, we download them  and provide as part of the issue context. Since all issues have been resolved, we evaluate each tool on the buggy app version by checking out the latest stable commit preceding the fix. For every issue, {\em each tool receives the same input}: the offline issue report, associated visual artifacts (if any), and pre-fix codebase. To ensure a fair comparison and reduce leakage, {\em baselines were permitted, but not explicitly instructed, to invoke these tools. {\tool} invokes them as part of its architecture.} Access to GitHub, commit history, pull requests, discussions, patches, and other online resources was disabled. We repeat this for every issue.}




\subsubsection{Metrics} 
At the method level, Accuracy@k measures the fraction of bugs for which at least one ground-truth faulty method appears among the top-$k$ ranked method candidates returned by a tool. We derive ground-truth faulty methods/files by mapping the developer fix to enclosing source entities, excluding tests, refactoring, etc. At the file level, Accuracy@k applies the same criterion to ranked files.
We define dataset-level accuracy as the mean over all the bugs.



\begin{table}[t]
\caption{Fault Localization Effectiveness (RQ1).} 
\vspace{-3pt}
\renewcommand{\arraystretch}{1.15}
\tabcolsep 2.5pt
\begin{tabular}{|c|l|c|c|c|c|}
\hline
\multicolumn{1}{|l|}{\multirow{2}{*}{\textbf{Dataset}}} &
  \multirow{2}{*}{\textbf{Model}} &
  \multicolumn{4}{c|}{\textbf{Acc@k (M/F): method/file-level top-k  accuracy  (\%)}} \\ \cline{3-6} 
\multicolumn{1}{|l|}{} &
   &
  \multicolumn{1}{l|}{\textbf{Acc@1 (M)}} &
  \multicolumn{1}{l|}{\textbf{Acc.@3 (M)}} &
  \multicolumn{1}{l|}{\textbf{Acc.@1 (F)}} &
  \textbf{Acc@3 (F)} \\ \hline
 & Cursor (+ Gemini Pro 3.1)         & 32.4 & 38.4 & 37.4 & 39.9 \\
                      Simple-      & Codex (+ GPT-5.6 Luna)& 42.2 & 48.9 & 46.3 & 51.7 \\
                      Note      & Claude Code (+ Opus 4.7)& 31.2 & 36.2 & 40.2 & 43.7 \\
                            & \textbf{\tool} (GPT-5.6 Luna) & {\bf 68.8} & {\bf 72.8} & {\bf 79.8} & {\bf 87.3} \\ \hline
  & Cursor (+ Gemini Pro 3.1)         & 28.6 & 43.6 & 39.6 & 47.1 \\
Anki-                            & Codex (+ GPT-5.6 Luna)& 50.8 & 55.8 & 51.8 & 59.3 \\
Droid                            & Claude Code (+ Opus 4.7)& 46 & 61 & 57.1 & 64.5 \\
                            & {\bf{\tool}} (+ GPT-5.6) & {\bf 64} & {\bf 76} & {\bf 75.3} & {\bf 84.5} \\ \hline
\multirow{4}{*}{Amaze}      & Cursor (+ Gemini Pro 3.1)         & 19.5 & 34 & 30 & 37.8 \\
                            & Codex (+ GPT-5.6 Luna)& 38.1 & 53.1 & 49.1 & 56.6 \\
                            & Claude Code (+ Opus 4.7)& 42.9 & 57.9 & 53.6 & 61.4 \\
                            & \textbf{\tool} (+ GPT-5.6) & {\bf 56.6} & {\bf 68.5} & {\bf 69.4} & {\bf 74.1} \\ \hline
   & Cursor (+ Gemini Pro 3.1)         & 16.4 & 25.3 & 23 & 30.6 \\
    K-9                            & Codex (+ GPT-5.6 Luna)& 40 & 45.2 & 41.8 & 58.5 \\
    Mail                        & Claude Code (+ Opus 4.7)& 36 & 51.4 & 47.9 & 54.5 \\
                            & \textbf{\tool} (GPT-5.6 Luna) & {\bf 57.5} & {\bf 62.6} & {\bf 60.6} & {\bf 67.3} \\ \hline
    & Cursor (+ Gemini Pro 3.1)         & 21.6 & 36.6 & 32.4 & 40.1 \\
New-                            & Codex (+ GPT-5.6 Luna)& 29.7 & 32.8 & 35.8 & 43.2 \\
    Pipe                        & Claude Code (+ Opus 4.7)& 27 & 42.6 & 38.4 & 45.5 \\
                            & \textbf{\tool} (GPT-5.6 Luna) & {\bf 48.6} & {\bf 53.6} & {\bf 59.8} & {\bf 67.2} \\ \hline
 & Cursor (+ Gemini Pro 3.1)         & 20.8 & 32.7 & 35.6 & 39.9  \\
Antenna-                            & Codex (+ GPT-5.6 Luna)& 23.7 & 32.8 & 38.8 & 43.2  \\
Pod                            & Claude Code (+ Opus 4.7)& 25.1 & 32.6 & 38.7 & 44.1 \\
                            & \textbf{\tool} (GPT-5.6 Luna) & {\bf 44.6} & {\bf 49} & {\bf 51.4} & {\bf 58.1}  \\ \hline
\end{tabular}%

\label{tab:rq1-results}
\end{table}



\begin{figure*}[t]
\centering

\begin{subfigure}[t]{0.28\textwidth}
    \centering
    \includegraphics[width=\linewidth]{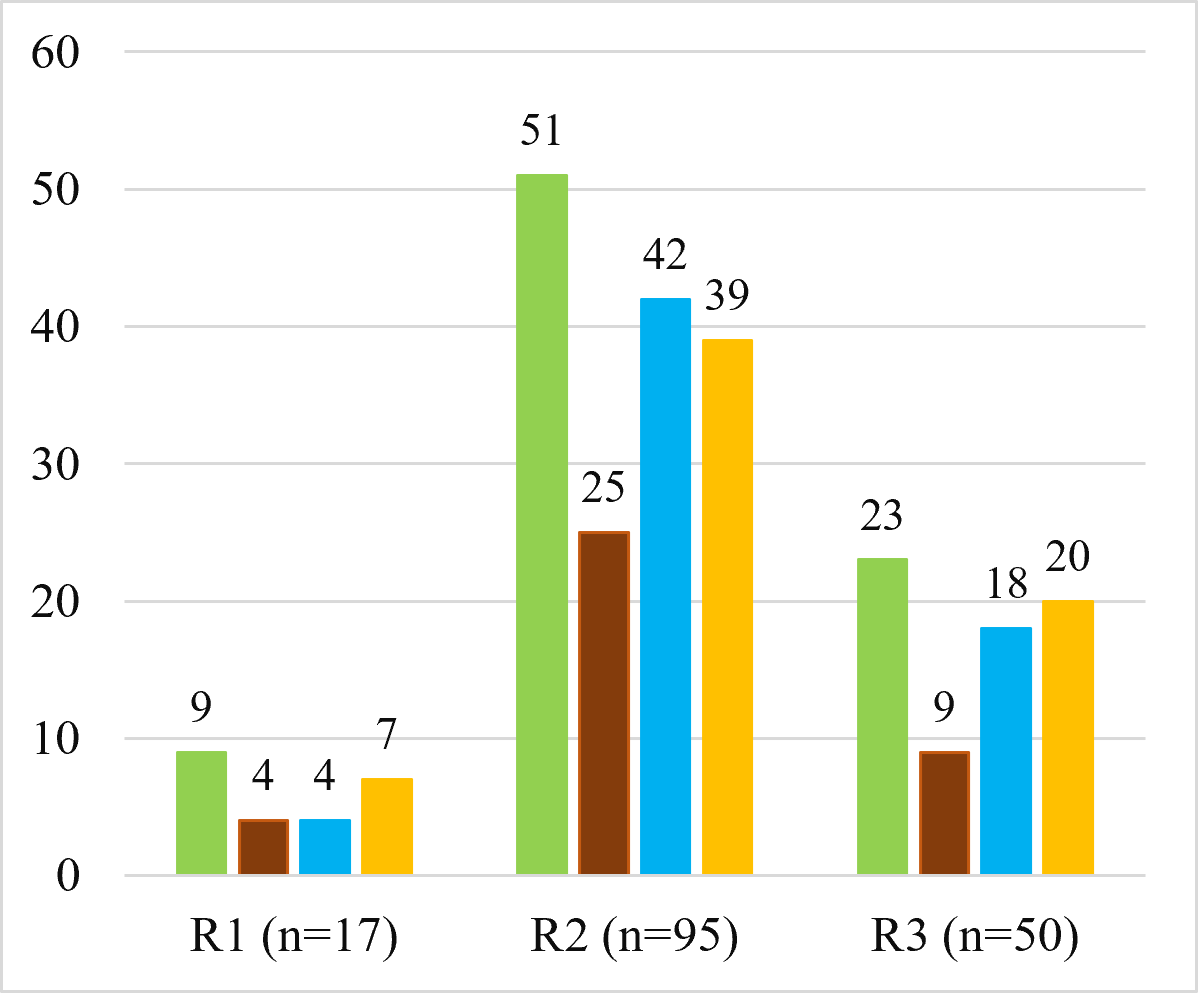}
    \caption{Reproduction Complexity}
    \label{fig:Rq1_strats_repro}
\end{subfigure}
\hspace{0.015\textwidth}
\begin{subfigure}[t]{0.28\textwidth}
    \centering
    \includegraphics[width=\linewidth]{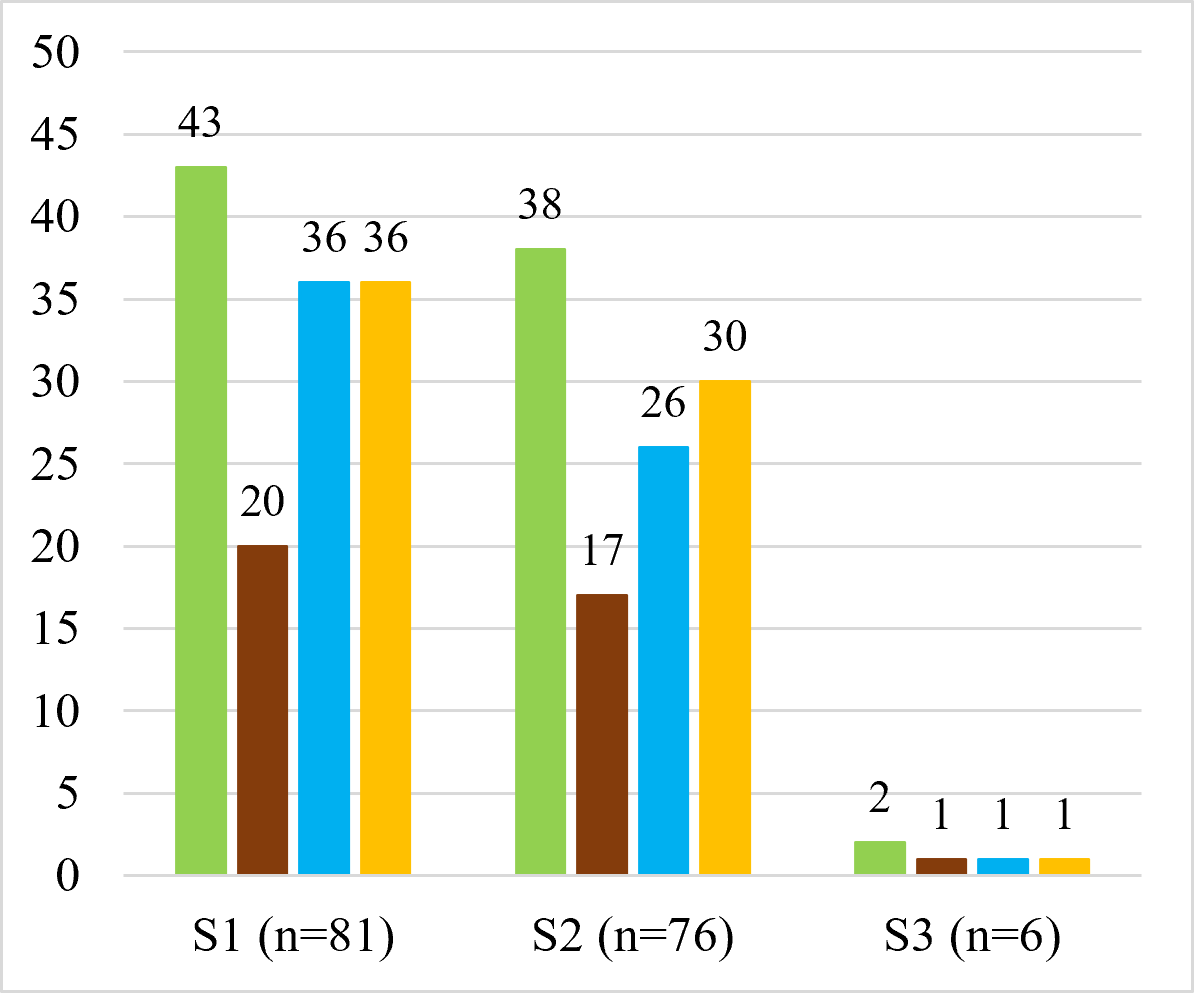}
    \caption{Fix/Bug Scope}
    \label{fig:rq1_strats_scope}
\end{subfigure}
\hspace{0.015\textwidth}
\begin{subfigure}[t]{0.28\textwidth}
    \centering
    \includegraphics[width=\linewidth]{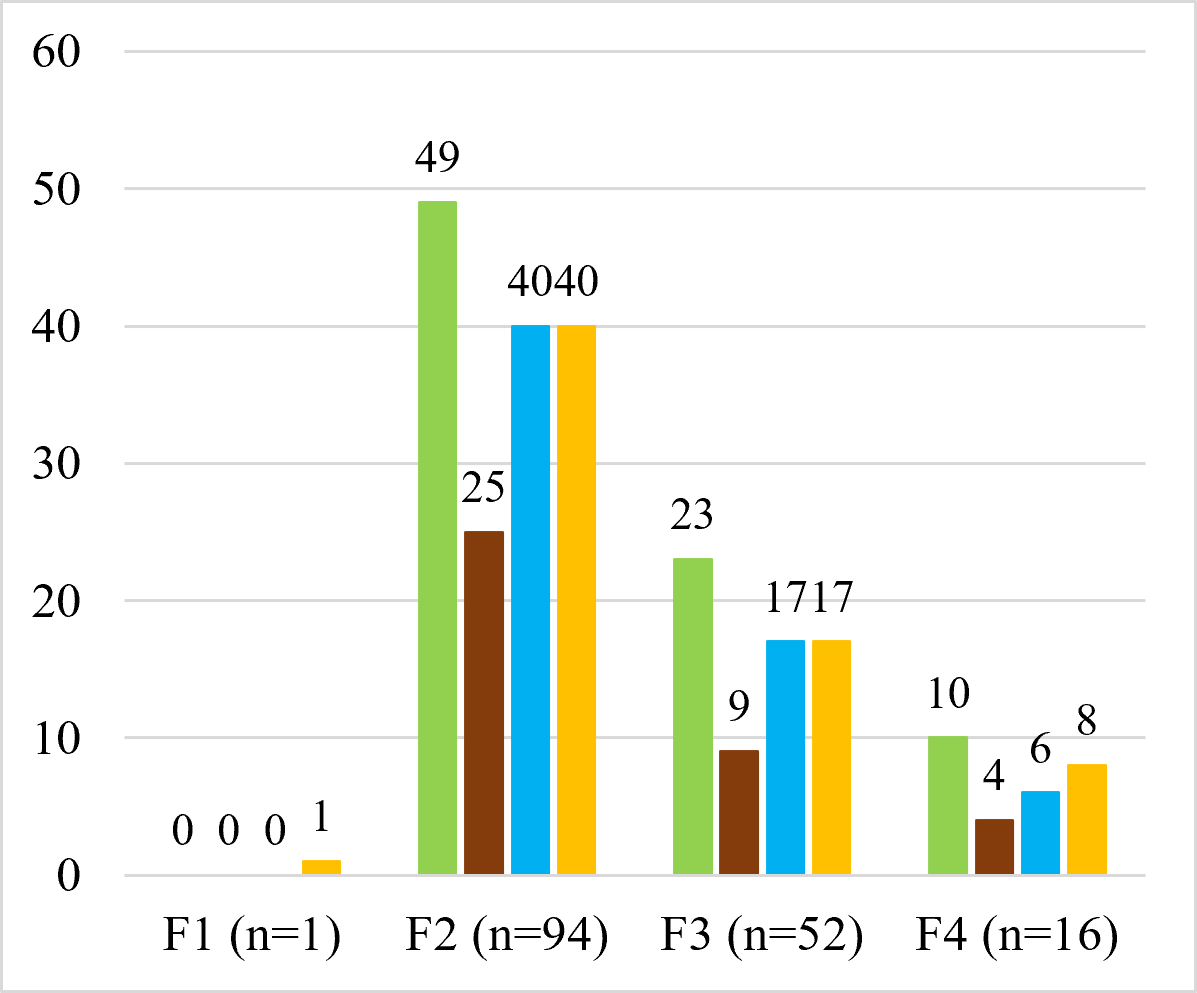}
    \caption{Fault Localization Difficulty}
    \label{fig:rq1_strats_fault}
\end{subfigure}
\hspace{0.01\textwidth}
\begin{minipage}[t]{0.08\textwidth}
    \centering
    \includegraphics[width=\linewidth]{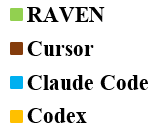}
\end{minipage}

\caption{Performance strata by bug characteristics.
\textbf{x-axis} = bug strata, \textbf{y-axis} = number of bugs for M. Acc@1. }
\vspace{-15pts}
\label{fig:rq1_stratification}
\end{figure*}


\subsubsection{Overall Results}
As seen in Table~\ref{tab:rq1-results}, {\tool} achieves the best performance across the RegDroid dataset. Across 187 bugs, it obtains 56.7\% Acc@1 at the method level, outperforming Codex by 51.5\% relative improvement in Acc@1(M). Its advantage over Cursor is 2.44X relative. Because {\tool} and Codex use the same base model, their comparison partially controls for foundation-model choice. The gains also hold at the file level and at Acc@3.
These results suggest that the advantage does not come merely from producing longer ranked lists, but from ranking the true faulty entity closer to the top.



\subsubsection{Stratified Analysis}
To understand \emph{where} and \emph{why} {\tool} succeeds relative to the baselines,
we stratify the results across three orthogonal dimensions:
reproduction complexity (R), fix/bug scope (S), and fault-localization difficulty (F) (See Table~\ref{strat:table}).
Fig.~\ref{fig:rq1_stratification} shows the stratified results in Acc@1(M). Two authors independently labeled each bug along the R, S, and F dimensions using
the issue report, reproduction script, patch, and source artifacts. Disagreements
were resolved through discussion to reach a consensus.

\begin{table}[t] 
    \centering    
    \caption{Issue-complexity strata used in RQ1: {\bf R: Reproduction Complexity}:  effort required to trigger a functional UI bug; {\bf S: Fix/Bug Scope}: How many methods and files
must be traversed to get to the bug; {\bf F: Fault Localization Difficulty}: the structural complexity of the reasoning path from an observable UI symptom to the faulty source entity.}
\label{strat:table}
    \begin{tabular}{|l|l|}
    \hline
        R1 & {\bf Single Step}: bugs are triggered by one discrete interaction\\
        & such as tapping a button, opening a screen, or selecting a menu\\
        & item, from a clean app state with no prior setup. \\ \hline
        R2 & {\bf Linear Sequence}: bugs require three or more explicitly described\\
        & sequential interactions from a clean app state; the steps form\\
        & a straight-line script with no branches or hidden preconditions. \\ \hline
        R3  & {\bf State-dependent}: bugs require a specific prior app or device state\\
        & that cannot be established by a simple linear interaction sequence,\\
        & such as being offline, having synced a large dataset, activating\\
        & a filtered view, or reproducing the bug only after a relaunch/crash. \\ \hline
        S1 & {\bf Micro}: fixes touch exactly one method in one file. \\ \hline
        S2 & {\bf Small}: fixes touch multiple methods within the same file,\\
        & requiring the localization agent to rank the correct method\\
        & among several co-located candidates. \\ \hline
        S3 & {\bf Medium}: fixes span multiple files within the same module\\
        & or package, requiring the agent to cross file boundaries. \\ \hline
        F1 & {\bf Shallow bugs} directly name the faulty method or class\\
        & in the issue, stack trace, log, or reproduction evidence,\\
        & requiring no traversal. \\ \hline
        F2 & {\bf Module-local} bugs: require inspecting 2–5 related methods within\\
        & the same module or package; the faulty method is not named. \\ \hline
        F3 & {\bf Cross-module} bugs: require tracing a causal chain across at\\
        & least two module or package boundaries within the same language. \\ \hline
        F4 & {\bf Cross-artifact} bugs: cross a language or artifact boundary. \\ \hline
    \end{tabular}
\end{table}

\subsubsection*{\bf \em Finding 1: {\tool} helps most when the issue text does not directly identify the fault}
The largest and most important improvements occur in F2 and F3, which together
cover most bugs in the benchmark. In F2, where the fault is module-local but not
named, {\tool} outperforms Claude Code and Codex by 9.5pp. In F3, where
the causal path crosses module boundaries, the gap increases to 11.5pp.
These results show that {\tool} is most useful when {\em fault
localization requires following execution-grounded dependencies} rather than simply
matching issue-report vocabulary to source-code names.

This is because the emulator replay identifies methods actually invoked during the
reported interaction, while the HDG exposes typed \textsc{Calls}, \textsc{Updates},
and \textsc{Overwrites} paths from the failed UI state to candidate methods.
This filters out plausible but unexecuted methods that coding agents often retrieve
since they are textually similar to the issue~report. The emulator replay of interactions produces a focused,~low-noise HDG, reducing unrelated siblings in the same handler.

In R2, multi-step sequences often activate intermediate callbacks
(lifecycle listeners, adapter observers, state transitions) that
fire between user interactions but are not mentioned by name in the issue.
{\tool}'s replay captures these in-between invocations explicitly, populating
TRIGGERS and UPDATES HDG edges. Cursor's low score reflects its
action-generation bias: it edits the syntactically prominent file
rather than tracing through the callback chain exposed by the interaction.

At S2, baselines struggle when multiple methods in~a file are textually related to the issue. In contrast, {\tool}'s runtime-grounded CALLS and OVERWRITES edges help identify which method was actually invoked and linked to the failed UI state, providing effective within-file disambiguation.

\subsubsection*{\bf \em Finding 2: Cross-artifact bugs validate the polyglot HDG design}
Interestingly, although F4 represents the most structurally complex localization setting, {\tool} achieves 0.625 Acc@1(M), its
highest absolute accuracy. This does not mean that F4 bugs are inherently easy. Rather, many cross-artifact bugs leave a strong visual footprint in the UI hierarchy,
such as an incorrect XML attribute, resource binding, or string resolution. {\tool}
can exploit this footprint because the HDG explicitly models \textsc{DeclaredIn},
\textsc{BindsTo}, and \textsc{ResolvesTo} edges that connect runtime widgets to
XML, resources, generated bindings, and source code. Thus, when tracking faults requires spanning these artifact boundaries, {\tool} can follow the typed paths, which are unavailable to coding agents.
This is evidence that {\em the polyglot HDG is useful for cross-artifact localization}.


At F3, {\tool}'s relative performance is the best. {\bf \em It achieves 44.2\% accuracy, compared with 32.7\% for Claude Code and Codex}. These bugs require tracing causal dependencies across module boundaries, where the issue text often describes only the UI symptom while the root cause lies in a distant data-access or state-management method. {\tool}'s HDG captures cross-module \textsc{Calls} and \textsc{Updates} edges, supported by HDG analysis and runtime coverage, 
allowing the localization agent to follow typed dependency paths rather than relying on textual similarity. Claude Code and Codex were observed to sometimes traverse such boundaries through tool calls, but they often {\em exhausted the token limit} before reaching the responsible method.

\subsubsection*{\bf \em Finding 3: {\tool} still struggles with state-heavy and distributed fixes}
{\tool}'s advantage narrows in the most difficult state-dependent and medium-scope
settings. In R3, all tools decline because the required precondition is often
underspecified in the issue report and difficult to reconstruct from text alone.
It declines least, suggesting that VLM-guided replay provides partial grounding,
but failures remain when the emulator cannot reach the relevant prior state. 
In S3, {\tool} matches Claude Code rather than strictly outperforming it. 
These bugs require fixes across multiple files within the same module, and {\tool}'s bounded HDG
expansion may miss longer causal chains spanning three or more files. In brief, {\tool}'s failures fall into three categories: failed or partial replay, missing HDG edges due to insufficient~expansion, and ambiguous patches where multiple methods are plausible. This suggests that adaptive graph expansion and stronger state reconstruction are important directions for improvement.

\subsection{Generalization to {\bf \em Recent-Issue Dataset} (RQ2)}
\label{sec:rq2}










To reduce potential data leakage, we collected a \textbf{\em contemporary extension} of RegDroid dataset. For each original app,~we searched issues opened and resolved between 2025 and 2026, applying the same inclusion criteria as RegDroid: the issue must describe an observable functional UI failure, have a reproducible pre-fix version, and include a patch that can be
mapped to faulty files or methods. 
Since these bugs (50 in total) come from the same repositories but emerged recently, they are unlikely to have been included in the baselines' training data at the time of our experiments. We call this the \textbf{\em Recent-issue (or Recent) dataset}. We used the same procedure as in RQ1.





\begin{table}[t]
\caption{Fault-localization accuracy on the Recent dataset}
\label{tab:rq2-results}
\renewcommand{\arraystretch}{1.15}
\vspace{-3pt}
\resizebox{\columnwidth}{!}{%
\begin{tabular}{|l|cccc|}
\hline
\multirow{2}{*}{\textbf{Model}} & \multicolumn{4}{c|}{\textbf{Acc@k (M/F): method/file-level top-k  accuracy  (\%)}}                            \\ \cline{2-5} 
 &
  \multicolumn{1}{l|}{\textbf{Acc@1 (M)}} &
  \multicolumn{1}{l|}{\textbf{Acc@3 (M)}} &
  \multicolumn{1}{l|}{\textbf{Acc@1 (F)}} &
  \multicolumn{1}{l|}{\textbf{Acc@3} (F)} \\ \hline
Cursor (+ Gemini Pro 3.1)                          & \multicolumn{1}{c|}{10.1} & \multicolumn{1}{c|}{18.4} & \multicolumn{1}{c|}{19.3} & 19.5 \\ \hline
Codex (+ GPT-5.6 Luna)                      & \multicolumn{1}{c|}{14.5} & \multicolumn{1}{c|}{20.2} & \multicolumn{1}{c|}{22.5} & 24.7 \\ \hline
Claude Code (+ Opus 4.7)                       & \multicolumn{1}{c|}{25.7} & \multicolumn{1}{c|}{27.9} & \multicolumn{1}{c|}{34.1} & 36.6 \\ \hline
\textbf{RAVEN (+ GPT-5.6) } &
  \multicolumn{1}{c|}{\textbf{45.6}} &
  \multicolumn{1}{c|}{\textbf{53.6}} &
  \multicolumn{1}{c|}{\textbf{57.3}} &
  {\bf 61.7} \\ \hline
\end{tabular}%
}
\end{table}

\subsubsection{Overall Results}
Compared with the original RegDroid benchmark, absolute accuracy is
lower on the Recent dataset for all agents. For example, {\tool}'s method-level
Acc@1 decreases from 56.7\% on RegDroid to 45.6\% on the recent dataset. This drop
indicates that RegDroid(New) forms a more difficult generalization scenario. However, as seen in Table~\ref{tab:rq2-results}, {\tool} remains the strongest one on the Recent dataset. At the method level, it achieves 45.6\% Acc@1, outperforming Codex, by 77.4\%. At the file level, it reaches 57.3\% Acc@1 and 61.7\% Acc@3, outperforming all coding-agent baselines. This result is important because the new issues are drawn from the same application domains but from a recent time period, suggesting that \tool's advantage is generalized well and not limited to the original RegDroid~benchmark. 


\subsubsection{\bf \em Finding 1: Recent bugs amplify the visual-to-code gap}
The Recent dataset exposes a recurring weakness of coding-agent baselines: they reason primarily from issue text and repository search, but functional UI bugs often become understandable only after observing the app execution. Many failures depend on callback order, lifecycle events, device-level events, or state transitions that are not explicitly named in the issue report. E.g., bugs involving lack of data synchronization (R2,R3) or wrong control flow (F2,F3) often require knowing which callbacks are actually invoked during the reported UI interaction. 
Cursor, Claude Code, and Codex did not effectively use parsing tools and emulators,  inferring statically and often missing dynamically registered callbacks, framework-invoked lifecycle methods, or event-order-dependent state updates. In contrast, \tool replays the interaction and records runtime HDG, allowing the localization agent to reason from the methods and callbacks actually exercised by the~failure.

\subsubsection{\bf \em Finding 2: Cross-artifact bugs expose the limits of repository search}
The performance gap is visible for the bugs whose causal paths cross artifact boundaries. A UI symptom such as a~disabled button may originate from an XML attribute, a generated \code{R.id} reference, a view-binding field, a Kotlin callback, or a lifecycle handler. Coding agents tend to approach this as a repository-retrieval problem: they search for files and methods textually related to the issue report. This works when the faulty method shares vocabulary with the report,~but it breaks down when the causal chain passes through XML layouts, generated bindings, resources, and Android framework callbacks. {\tool} is designed to overcome this challenge. The HDG contains typed cross-artifact edges such as \textsc{DeclaredIn}, \textsc{BindsTo}, and \textsc{ResolvesTo}, etc.
which allow the localization agent to traverse from a runtime widget to its XML declaration, resource binding, and source-code update site. With that support, \tool can localize faults that are visually apparent in the UI but textually distant from the issue report.

\subsubsection{\bf \em Finding 3: Execution-based grounding controls the search space in large apps}
A second reason for the performance gap is search-space control. Large Android apps such as AnkiDroid
and K-9 Mail contain hundreds of source files, many of which contain methods that are semantically plausible given the issue text for UI problems (e.g., ‘SAVE’ button disabled). Coding agents often inspect files that appear relevant by keyword or embedding similarity but are not involved in the failing execution. This can exhaust their context budget before they reach the buggy file. {\tool} avoids this failure by using emulator replay to construct a covered-file seed set and restricting localization to HDG nodes reachable from the failed UI property via typed edges. Therefore, without searching in a large number of files and methods in the whole repository; the localization agent reasons over an execution-grounded subgraph centered on the reproduced failure.

\subsection{Ablation Study (RQ3)}
\label{sec:rq3}

\subsubsection{Baselines} To study the contribution of each agent to~the performance of {\tool}, we build the following ablated variants. 1) \textbf{{\tool}-FLOnly} runs with only the localization agent on the raw issue report and asks it to rank suspicious methods and files based on the issue content. This variant highlights the contributions of the UI sequence reconstruction agent with execution grounding and of the HDG structure. 2) \textbf{{\tool}-NoLoop} keeps the full pipeline but disables the execution-grounded verification loop. This variant does not remove UI sequence
reconstruction itself; rather, it measures the contribution of the replay verification loop in validating/refining reconstructed sequences. 3) \textbf{{\tool}-NoHDG} removes the HDG construction agent. This variant measures the contribution of the HDG beyond raw execution evidence.

Removing the UI sequence reconstruction agent will break the end-to-end workflow. Thus, we study the effectiveness of the sequence reconstruction agent+replay verification loop ({\tool}-NoLoop measures that verification's contribution). 

\subsubsection{Empirical Results}

As seen in Table~\ref{tab:rq3-ablation-results}, the full {\tool} pipeline substantially outperforms all ablated variants across every retrieval depth. The strongest ablation is {\tool}-NoHDG, which reaches 20\% File Acc@3 and 22\% File Acc@5.

These results suggest that the components of {\tool} are complementary rather than redundant. {\tool}-FLOnly performs poorly, showing that the {\em issue report alone provides insufficient evidence for reliable localization in polyglot UI bugs}. {\tool}-NoLoop improves over {\tool}-FLOnly, but remains far below the full system, indicating that {\em replay-derived UI sequence reconstruction is useful but needs execution-grounded verification} to avoid propagating incomplete or incorrect failure sequences. {\tool}-NoHDG performs best among the ablations, showing that raw execution evidence already helps localization; however, the performance gap from the full pipeline's indicates that HDG-based reasoning is~critical for connecting UI symptoms to the {\em relevant files across callbacks, resources, layouts, and programming~languages}. 

\begin{wraptable}{r}{0.49\columnwidth}
\vspace{-10pt}
\centering
\caption{Ablation Study on Recent-Issue Dataset (RQ3)}
\label{tab:rq3-ablation-results}
\vspace{-3pt}
\renewcommand{\arraystretch}{1.15}
\footnotesize
\resizebox{\linewidth}{!}{%
\begin{tabular}{|l|ccc|}
\hline
Variant 
& \multicolumn{1}{c|}{\textbf{Acc@1 (F)}} 
& \multicolumn{1}{c|}{\textbf{Acc@3 (F)}} 
& \multicolumn{1}{c|}{\textbf{Acc@5 (F)}} \\ \hline

{\tool}-FLOnly 
& \multicolumn{1}{c|}{0} 
& \multicolumn{1}{c|}{4} 
& 10 \\ \hline

{\tool}-NoLoop 
& \multicolumn{1}{c|}{0} 
& \multicolumn{1}{c|}{14} 
& 14 \\ \hline

{\tool}-NoHDG 
& \multicolumn{1}{c|}{4} 
& \multicolumn{1}{c|}{20} 
& 22 \\ \hline

\textbf{{\tool}} 
& \multicolumn{1}{c|}{\textbf{57.3}} 
& \multicolumn{1}{c|}{\textbf{61.7}} 
& \textbf{64.0} \\ \hline
\end{tabular}%
}
\vspace{-8pt}
\end{wraptable}

Table~\ref{tab:feedback_loop_summary} evaluates the intermediate effectiveness of
{\tool}'s UI reconstruction and adaptive replay subsystem on Recent-issue dataset. Exact Match
means that the generated sequence reaches the reported failure state; Prefix Match
means that replay reaches a valid intermediate state and collects partial execution
sequence. Exact Match is a subset of
Prefix Match. The initial VLM-generated script exactly reproduces 27 bugs (54\%) and reaches at least a valid prefix for 31 bugs (62\%), i.e., the VLM can translate
issue reports and visual artifacts into executable UI actions. 

\begin{wraptable}{r}{0.54\columnwidth}
\vspace{-8pt}
\centering
\caption{Sensitivity analysis of UI sequence reconstruction and execution-verified replay. Outcomes are cumulative after each feedback attempt (RQ3).}
\label{tab:feedback_loop_summary}
\vspace{-4pt}

\renewcommand{\arraystretch}{1.15}
\scriptsize
\resizebox{\linewidth}{!}{%
\begin{tabular}{|c|c|c|c|}
\hline
\textbf{Feedback Attempt} &
\textbf{Exact Match} &
\textbf{Prefix Match} &
\textbf{Unresolved} \\
\hline
Initial replay
& 27 (54\%)
& 31 (62\%)
& 19 (38\%) \\
\hline
After 1 repair
& 34 (68\%)
& 37 (74\%)
& 13 (26\%) \\
\hline
After 2 repairs
& 35 (70\%)
& 44 (88\%)
& 6 (12\%) \\
\hline
\end{tabular}%
}
\vspace{-8pt}
\end{wraptable}

However, 19 bugs
(38\%) remain unresolved after the first replay due to missing widgets, ambiguous
targets, unexpected screens, or unevaluable assertions.

The execution-verified loop improves replay quality. After one
repair iteration, Exact Match increases from 54\% to 68\%, and unresolved cases
drop from 38\% to 26\%. 
Across two repair iterations, feedback recovers 8 additional exact reproductions and 13 additional prefix matches.


\subsection{Performance under Different Foundation Models (RQ4)}
\label{sec:rq4}


\subsubsection{Experimental Procedure}





To experiment with different base models, we instantiate the full pipeline with three multimodal LLMs: \textit{GPT-5.6 Luna}, \textit{Gemini 3 Pro}, and \textit{Claude 3.5 Sonnet}. We test them on the dataset from Section ~\ref{sec:rq2}.


\subsubsection{Empirical Results}

\begin{wraptable}{r}{0.56\columnwidth}
\vspace{-8pt}
\centering
\caption{Performance Comparison under Different VLMs/LLMs (RQ4)}
\label{tab:rq4-vlm-comparison}
\vspace{-4pt}

\scriptsize
\resizebox{\linewidth}{!}{%
\begin{tabular}{|l|ccc|}
\hline
\multirow{2}{*}{\textbf{Metrics}}
& \multicolumn{3}{c|}{\textbf{Visual LMs as Agents in the Pipeline}} \\ \cline{2-4}

& \multicolumn{1}{l|}{\textbf{GPT-5.6 Luna}}
& \multicolumn{1}{l|}{\textbf{Gemini 3 Pro}}
& \multicolumn{1}{l|}{\textbf{Claude 3.5 Sonnet}} \\
\hline

Latency (TTFT per call (s))
& \multicolumn{1}{c|}{2.9}
& \multicolumn{1}{c|}{38.0}
& 5.6 \\
\hline

Output throughput (tok/s)
& \multicolumn{1}{c|}{135}
& \multicolumn{1}{c|}{140}
& 52 \\
\hline

Total time per bug (s)
& \multicolumn{1}{c|}{32}
& \multicolumn{1}{c|}{133}
& 47 \\
\hline

Method Acc@1 (\%)
& \multicolumn{1}{c|}{45.6}
& \multicolumn{1}{c|}{37.2}
& 38.1 \\
\hline

File Acc@1 (\%)
& \multicolumn{1}{c|}{57.3}
& \multicolumn{1}{c|}{45.4}
& 48.3 \\
\hline
\end{tabular}%
}

\vspace{-8pt}
\end{wraptable}

Table~\ref{tab:rq4-vlm-comparison} shows that {\tool}'s localization accuracy varies across different base models. GPT-5.6 Luna achieves the highest localization performance, with 45.6\% Acc@1(M) and 57.3\% Acc@1(F). Claude 3.5 Sonnet achieves 38.1\% Acc@1(M) and 48.3\% Acc@1(F), while Gemini 3 Pro achieves 37.2\% Acc@1(M) and 45.4\% Acc@1(F). Thus, the difference between the highest and lowest-performing models is 8.4 percentage points at the method level and 11.9 percentage points at the file level. Although the choice of foundation model affects absolute accuracy, all three configurations benefit from the same execution-grounded replay, polyglot HDG, and iterative graph-guided localization pipeline.

The main difference also lies in efficiency. GPT-5.6 Luna provides the best latency profile, with a Time To First Token (TTFT) of 2.9 seconds and an average root-cause localization time of 32 seconds per bug. Gemini 3 Pro has the highest output throughput at 140 tokens/s, but its large TTFT of 38.0 seconds leads to the highest total time per bug at 133 seconds. Claude 3.5 Sonnet has a TTFT of 5.6 seconds and requires 47 seconds per bug, while also having the lowest output throughput at 52 tokens/s. Overall, GPT-5.6 Luna achieves both the highest localization accuracy and the lowest end-to-end localization time among the evaluated models.

\subsubsection*{\bf \em Threats to Validity}

We used real-world bugs from RegDroid and a recent-issue extension, both datasets might not be representative. 
Another threat is that UI reproduction quality can be ambiguous when issue reports are incomplete, so we treat replay success as an intermediate measure. 
Baseline fairness is also a concern because coding agents differ in tool use and repository-navigation strategies; we mitigate this by giving all agents the same input and external tools/emulator. {\tool} uses LLMs both for cross-artifact edge recovery and iterative graph traversal, introducing nondeterminism into HDG construction and localization. We constrain both stages using a fixed node/edge taxonomy, runtime-supported dependencies, and bounded graph traversal.


\section{Related Work}


\textbf{Bug Reproduction and Non-Crash Functional Bug Detection.}
Automated Android bug reproduction has progressed from NLP-guided search, such as ReCDroid~\cite{zhao2019recdroid} and ReproBot~\cite{zhang2023reprobot}, to LLM-based action generation. AdbGPT~\cite{feng2024adbgpt} uses few-shot chain-of-thought S2R extraction; ReBL~\cite{wang2024rebl} introduces a feedback-driven loop for crash reproduction; TreeMind~\cite{chen2026treemindautomaticallyreproducingandroid} combines MCTS with LLM reasoning; and LTGDroid~\cite{xiao2026enhancingllmbasedbugreproduction} and BugRepro~\cite{Yin_2026} improve reproduction using visual pre-assessment and domain-specific knowledge. These tools focus on triggering symptoms and stop at reproduction. LadyBug~\cite{mahmud2025ladybuggithubbotuienhanced} can localize crashing bugs on a file-level but requires manual reproduction of the bugs.
Non-crash functional bug detection has been studied by Odin~\cite{su2021odin}, Genie~\cite{genie}, VisionDroid~\cite{DBLP:journals/tse/LiuLCWCWWHW25}, and Trident~\cite{trident2024}; Ju et al.~\cite{ju2024multimodal} further study LLMs as test oracles for non-crash bugs. Android bug research builds on several public bug datasets (Themis~\cite{su2021themis}, AndroR2~\cite{wendland2021andror2}, Odin~\cite{su2021odin}). However, they do not contain a rich set of non-crashing functional faults.

\textbf{Coding Agents, Graph-Based Localization, and LLM-FL.}
Claude Code~\cite{anthropic2025claudecode}, Cursor~\cite{cursor2025}, Codex~\cite{openai2025codex}, Agentless~\cite{xia2024agentless}, and SWE-agent~\cite{yang2024sweagentagentcomputerinterfacesenable,jimenez2024swebenchlanguagemodelsresolve}, frame fault localization as repo-level reasoning. However, they lack explicit mechanisms for Android's polyglot artifact structure, emulator grounding, and cross-artifact reasoning. Graph-based localization tools such as LocAgent~\cite{chen-etal-2025-locagent}, CoSIL~\cite{cosil2025}, and OrcaLoca~\cite{orcaloca2025} build heterogeneous repository graphs and achieve strong results, but operate without UI execution evidence, UI hierarchy snapshots, or Android-specific dependency edges. Closer to {\tool}'s visual grounding, DroidBot-GPT~\cite{wen2024droidbotgptgptpowereduiautomation}, V2S/V2S+~\cite{v2s}, and GIFdroid~\cite{gifdroid} translate screen recordings into executable actions, but do not produce source-level FL. Mahmud et al.~\cite{mahmud2023gui} and the Buggy UI Localization line of work~\cite{saha2024buggyui,mahmud2023rapidbugresolutionandroid} use GUI evidence for screen-level localization.

\section{Conclusion}

We presented {\tool}, a multi-agent framework for localizing functional UI bugs in Android applications. {\tool} bridges the visual-to-code gap by reconstructing reported UI interactions with a VLM, grounding them through adaptive emulator replay, and constructing an execution-guided Polyglot Heterogeneous Dependency Graph that connects runtime UI behavior to Android source artifacts across XML, resources, generated bindings, Kotlin/Java code, and framework callbacks. {\tool} then performs iterative LLM-guided root-cause analysis over this graph, progressively inspecting graph-connected source artifacts while retaining the traversal and localization history until it identifies the code that best explains the observed failure. Our evaluation shows that {\tool} consistently improves fault localization over strong coding-agent baselines, generalizes to recently reported real-world bugs, and remains effective across different foundation models. These results demonstrate the value of combining runtime evidence, explicit cross-artifact dependencies, and structured iterative reasoning for localizing functional UI bugs whose causes are otherwise difficult to infer from issue reports alone.



\section{Data Availability}

Data/code is available in {\color{black}{project's website~\cite{ravengithub}}}.

\balance

\bibliographystyle{ACM-Reference-Format}

\bibliography{references}

\end{document}